\documentclass[journal]{IEEEtran}
\usepackage{cite}
\usepackage{amsmath,amssymb,amsfonts}
\usepackage{graphicx}
\usepackage{textcomp}
\usepackage{nicefrac}
\usepackage{url}

\begin{document}

\title{Optimization of Beam Veto Hodoscope Segments for the J-PARC E45 Experiment}

\author{Jae~Jin~Lee, Jun~Hyung~Park, Philip L. Cole, Hiroyuki~Sako, and Shin~Hyung~Kim for the J-PARC E45 Collaboration%
\thanks{J. J. Lee, J. H. Park, and S. H. Kim are with the Department of Physics, Kyungpook National University, Daegu 41566, Republic of Korea. Corresponding author: S. H. Kim (e-mail: shinhyung@knu.ac.kr).}%
\thanks{P. L. Cole is with the Center for Midstream Management and
Science, Lamar University, Beaumont, TX 77710 USA.}
\thanks{H. Sako is with Advanced Science Research Center, Japan Atomic Energy Agency (JAEA), Tokai, Ibaraki 319-1195, Japan.}%
}

\maketitle

\begin{abstract}
  An online beam-veto trigger was developed for the J-PARC E45 experiment to reject incident beam 
  particles that pass through the experimental target without interacting. The system consists of 
  three segmented hodoscopes, and non-interacting beam events are identified from the combination of hit segments in the three detectors using a three-dimensional (3-D) matrix trigger. At an incident beam intensity of approximately $10^{6}$ particles per spill, with a 4.24-s spill cycle and a 2-s flat top, high detection efficiency and stable high-rate response of each hodoscope segment are essential. This study focuses on the optimization of a beam-veto hodoscope segment constructed from a $2\times10\times140~\mathrm{mm}^{3}$ EJ-212 plastic scintillator with an embedded wavelength-shifting fiber and silicon photomultiplier (SiPM) readout. The segment performance was evaluated using beta rays from a $^{90}$Sr source, selected by the coincidence of two 2-mm-thick trigger counters. Geant4 simulations showed that the energy deposited by the selected beta rays is comparable to that expected from 1-GeV/$c$ pions, supporting their use as a proxy for the segment characterization. The SiPM bias voltage and discriminator threshold were jointly optimized using the measured photoelectron yield and dark-count rate. At the adopted operating conditions of 56~V and a 2.5-photoelectron threshold, the segment achieved a detection efficiency of $99.453^{+0.073}_{-0.083}\%$. The mean response remained stable within 1.2\% under LED-driven pulsed loading up to 500~kHz. Incorporating the measured segment efficiency into a full-setup simulation yielded a projected beam-veto efficiency of 97.72\% for the 3-D matrix trigger, with a reaction-event over-veto fraction of 1.1\%.
\end{abstract}


\section{Introduction}
\label{sec:intro}

\begin{figure}[!t]
\centering
\includegraphics[width=\columnwidth]{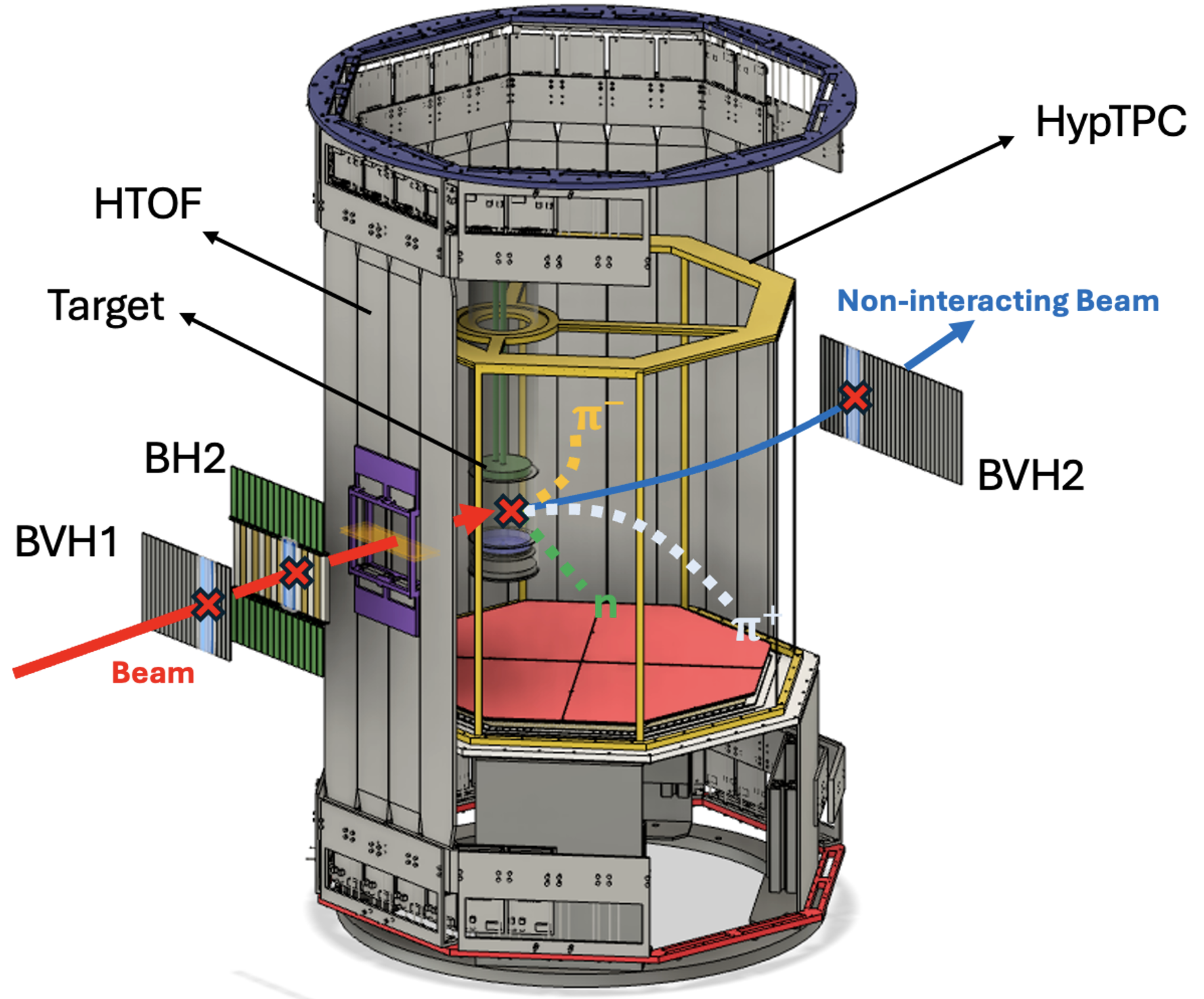}
  \caption{Schematic layout of the three-dimensional matrix beam-veto
  system and the central detectors of the Hyperon Spectrometer. The
  liquid-hydrogen (LH$_2$) reaction target is located inside the HypTPC
  tracking volume, and the HypTPC is surrounded by the hodoscope
  time-of-flight detector (HTOF). BVH1 and the existing BH2 counter are
  positioned upstream of the target, whereas BVH2 is located downstream.
  The solid trajectory, shown in red upstream and blue downstream of the
  target, represents a non-interacting beam particle, with the crosses
  marking its corresponding hit segments in BVH1, BH2, and BVH2. The
  dashed trajectories represent particles produced by a reaction in the
  target.}
\label{fig:setup}
\end{figure}

\IEEEPARstart{T}{he} J-PARC E45 experiment investigates nucleon resonances through pion-induced 
three-body reactions, including $\pi^\pm p\rightarrow\pi\pi N$, with secondary pion beams of 
0.7--2.0~GeV/$c$ at the K1.8 beam line~\cite{e45proposal}. As shown in Fig. \ref{fig:setup},
the detector is based on the Hyperon Spectrometer, which consists of
a target located inside the tracking volume of the HypTPC, a segmented
hodoscope time-of-flight detector (HTOF) surrounding the HypTPC, and
an approximately $1$-T superconducting magnet (SHS) \cite{kim2019,ahn2023}. The HTOF measures the
timing of outgoing charged particles and provides the hit multiplicity
used in the main event trigger.

Since the reactions of interest contain at least two charged particles
in the final state, the main E45 trigger requires hits in two or more
HTOF segments. However, non-interacting beam particles passing through
the experimental target can also traverse two adjacent HTOF segments
because of their finite incidence angle and consequently satisfy the
main-trigger condition. A simulation using Geant4~\cite{geant4a,geant4b} estimated the probability
of such false triggers to be approximately $0.7\%$. At the expected
beam intensity of $10^{6}$ particles per spill, which corresponds to an
average rate of 500~kHz during the 2-s flat top of each 4.24-s cycle, this amounts to a
false-trigger rate of approximately 7~k/spill. For
comparison, the data-acquisition (DAQ) efficiency remains above $80\%$ at a trigger rate
of approximately 3~k/spill. 
The beam-induced
false triggers alone would therefore substantially exceed the desirable
operating rate, necessitating an online beam-veto system.

To suppress this background while minimizing the accidental rejection
of genuine reaction events, a three-dimensional (3-D) matrix beam-veto
system was developed. As illustrated in Fig.~\ref{fig:setup}, the system
uses three segmented hodoscopes arranged along the beam direction:
BVH1 is located farther upstream, BH2 immediately upstream of the HypTPC, 
and BVH2 downstream of the HypTPC region. A non-interacting beam particle 
produces a correlated combination
of hit segments in the three detector planes according to its trajectory,
whereas reaction products generally produce different combinations.
The 3-D matrix trigger therefore vetoes segment combinations compatible
with through-going beam particles while accepting other combinations,
thereby suppressing the beam background with minimal loss of genuine
reaction events.

The system incorporates the existing BH2 beam-timing counter, which
provides the start time ($T_0$) for the time-of-flight measurement with the
HTOF and the timing reference for the trigger, together with the two newly
developed segmented hodoscopes, BVH1 and BVH2. 
For the adopted segment width of $10~\mathrm{mm}$,
the maximum beam rate incident on an individual segment was estimated
to be approximately $111~\mathrm{kHz}$ from an analysis of previous
pion-beam data taken at the K1.8 beam line. This expected rate was used
as a design requirement for the new veto-counter segments and motivated
the optimization study presented in this work.

This paper reports the laboratory characterization and optimization of a 
fiber-readout BVH segment, together with a simulation-based projection of 
the 3-D matrix beam-veto performance. A $^{90}$Sr source was used for the 
laboratory measurements and
two 2-mm-thick trigger counters, T1 and T2, were 
used to select penetrating beta rays from the source. Geant4 simulations 
showed that the energy deposited in a BVH segment by the selected beta rays 
is comparable to that deposited by pions in the E45 experiment, supporting 
the use of the $^{90}$Sr source for the segment optimization. The measured 
segment efficiency was subsequently used as an input to the full-setup 
simulation of the 3-D matrix beam-veto system.

\section{Detector Configuration}
\label{sec:configuration}

\subsection{Scintillator and Wavelength-Shifting Fiber}

Each BVH segment is fabricated from EJ-212 plastic scintillator with dimensions $2~\mathrm{mm}$
(thickness)$\times10~\mathrm{mm}$ (width)$\times140~\mathrm{mm}$ (length)~\cite{ej212}. 
The 2-mm thickness was chosen to minimize the material budget before the beam reaches the 
experiment target.
The scintillator, whose emission maximum is approximately 423~nm, is wrapped 
in polytetrafluoroethylene (PTFE) tape as a diffuse reflector.

\begin{figure}[!t]
\centering
\includegraphics[width=\columnwidth]{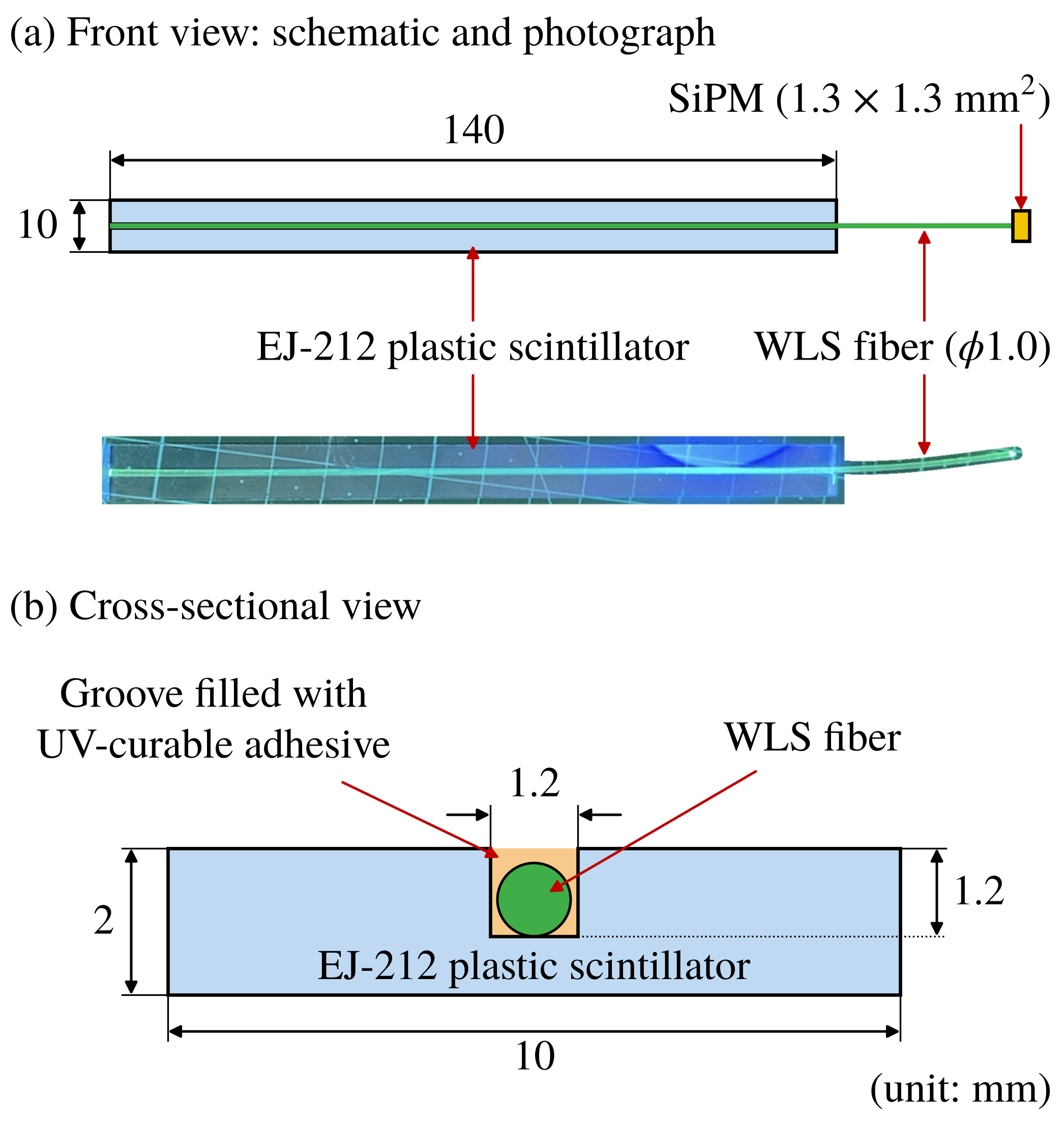}
  \caption{(a) Front-view schematic of the BVH segment (top) and photograph
  of the segment before PTFE wrapping (bottom). Both show the readout end
  on the right. 
  (b) Cross section of the segment showing the WLS fiber secured
  in the $1.2 \times 1.2~\mathrm{mm}^2$ groove with a UV-curable adhesive.
  }

\label{fig:hardware}
\end{figure}

As shown in Fig.~\ref{fig:hardware}, a 1.0-mm-diameter Kuraray Y-11(200) 
single-clad wavelength-shifting (WLS) fiber~\cite{y11} was embedded in a 
longitudinal groove machined along the center of the scintillator. The groove 
was 1.2~mm wide and 1.2~mm deep, and the fiber was fixed in place with a 
UV-curable adhesive. 
The fiber absorbs scintillation light near its 430 nm absorption peak and
re-emits it isotropically at 476 nm.
One end of the WLS fiber was optically coupled using 
optical grease to a Hamamatsu S13360-1375PE silicon photomultiplier (SiPM), 
which has a $1.3\times1.3~\mathrm{mm}^{2}$ active area~\cite{s13360}.
The photon-detection efficiency of the SiPM reaches its maximum near 450~nm.

\subsection{Readout Electronics}

The SiPM signals were read out using an EASIROC-based module 
\cite{callier2012,nakamura2015}. EASIROC provides separate slow-shaper charge 
and fast-discriminator paths for SiPM signals. The slow-shaper output is 
digitized by an ADC, while an FPGA-based TDC records the leading and trailing 
edges of the discriminator output, from which the time over threshold (ToT) is 
determined. For the bench measurements, the ADC sampling timing was adjusted 
to the slow-shaper peak, and the ADC charge information was used for the 
single-photoelectron calibration. During beam operation, the charge is determined 
from the ToT information using the calibrated relationship between ToT and ADC charge. 

\section{Measurement and Calibration}
\label{sec:methods}

\subsection{$^{90}$Sr Test Setup and Deposited-Energy Comparison}
\label{sec:telescope}

\begin{figure}[!t]
\centering
\includegraphics[width=\columnwidth]{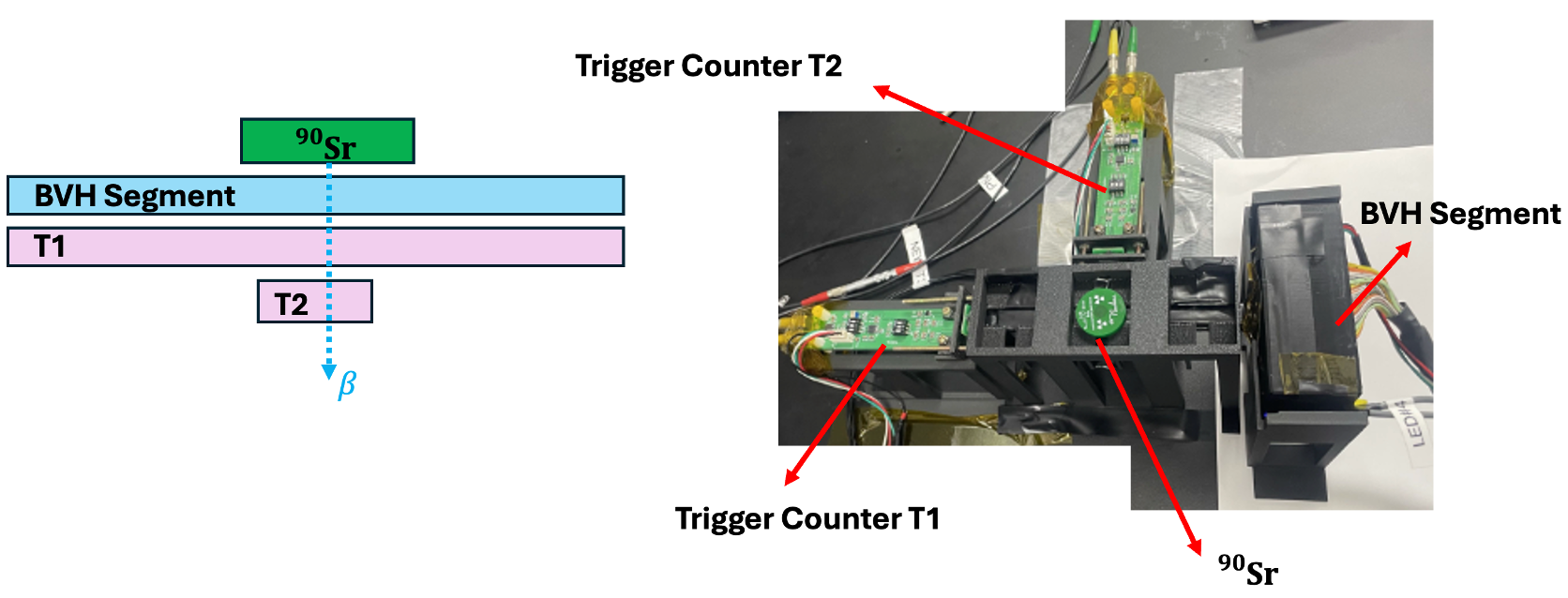}
  \caption{Experimental setup for the ${}^{90}$Sr source measurement. 
  The schematic (left) shows the arrangement of the ${}^{90}$Sr source, 
  the BVH segment under test, and the T1 and T2 trigger counters. 
  The photograph (right) shows the corresponding laboratory setup. 
  Events were selected by requiring coincident signals from T1 and T2.}
  \label{fig:srsetup}
\end{figure}

As shown in Fig.~\ref{fig:srsetup}, a ${}^{90}$Sr source was placed upstream of the BVH segment 
under test. Two trigger counters, T1 immediately downstream of the BVH segment and T2 farther 
downstream, were arranged with their long axes perpendicular to each other. 
Both counters were fabricated from $2 \times 10 \times 140~\mathrm{mm}^{3}$ EJ-212 scintillators. 
Events were triggered by requiring coincident signals from T1 and T2, thereby selecting beta rays
that traversed the BVH segment and both trigger counters.

\begin{figure}[!t]
\centering
\includegraphics[width=\columnwidth]{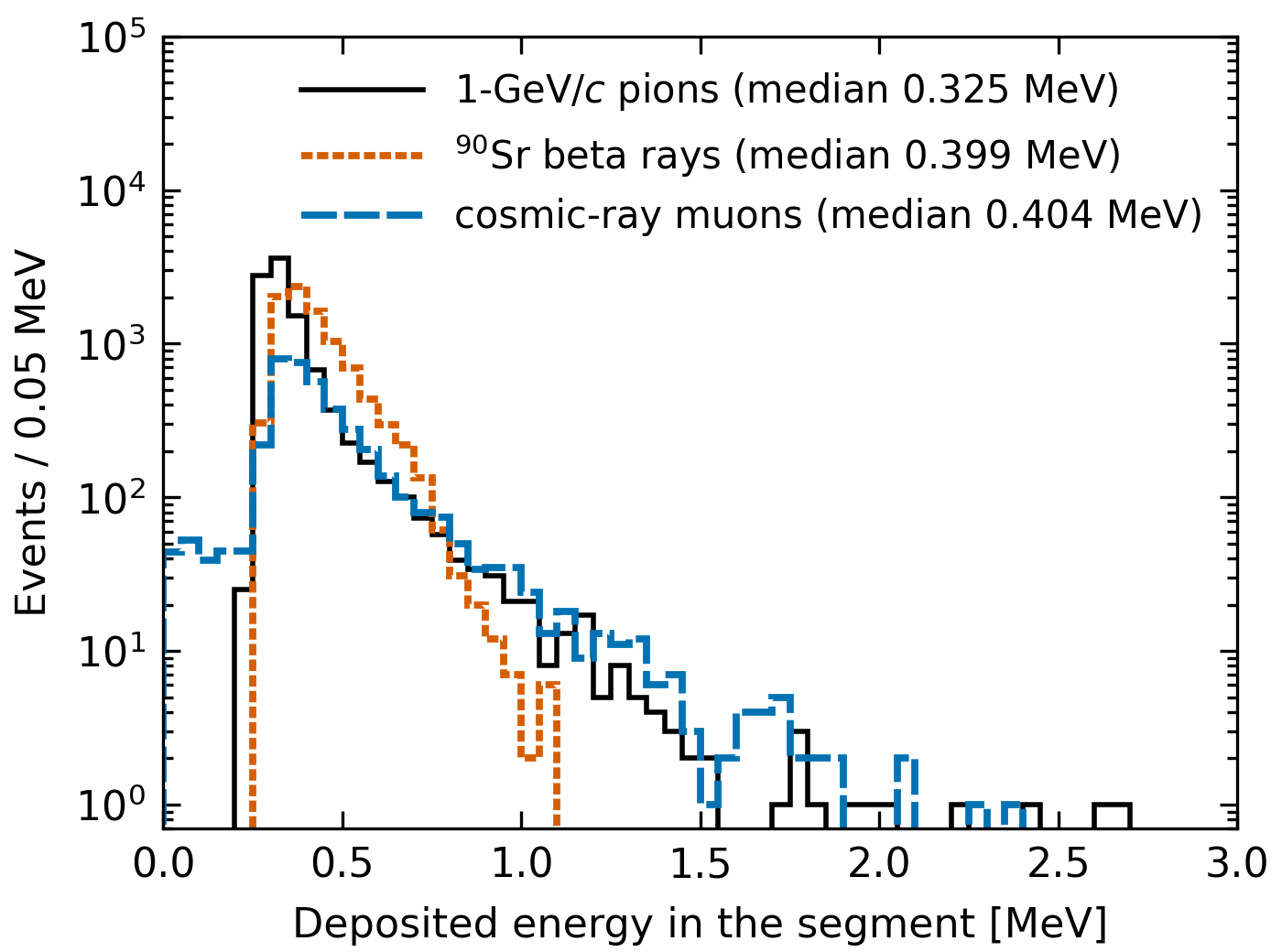}
  \caption{Geant4-simulated energy-deposition distributions in a 
  2-mm-thick BVH segment for 1-GeV/$c$ pions (solid line), beta rays 
  from the ${}^{90}$Sr source selected by the T1--T2 coincidence (dotted 
  line), and cosmic-ray muons (dashed line). The median deposited 
  energies are 0.325, 0.399, and 0.404~MeV, respectively.}
\label{fig:edep}
\end{figure}

A Geant4 simulation was performed to characterize the beta rays 
selected by the T1--T2 coincidence and to compare their energy deposition in a 2-mm-thick 
BVH segment with that of 1-GeV/$c$ pions and cosmic-ray muons. The coincidence condition 
predominantly selected beta rays with kinetic energies above approximately 1.3~MeV. 
The median deposited energies for 1-GeV/$c$ pions, the selected beta rays, and cosmic-ray muons
were 0.325, 0.399, and 0.404~MeV, respectively, as shown in Fig.~\ref{fig:edep}. 
The comparable deposited-energy scales support the use of the ${}^{90}$Sr source measurement 
to characterize the BVH response under conditions relevant to beam operation in the E45 experiment.

\subsection{Single-Photoelectron Calibration}
\label{sec:spe}

\begin{figure}[!t]
\centering
\includegraphics[width=\columnwidth]{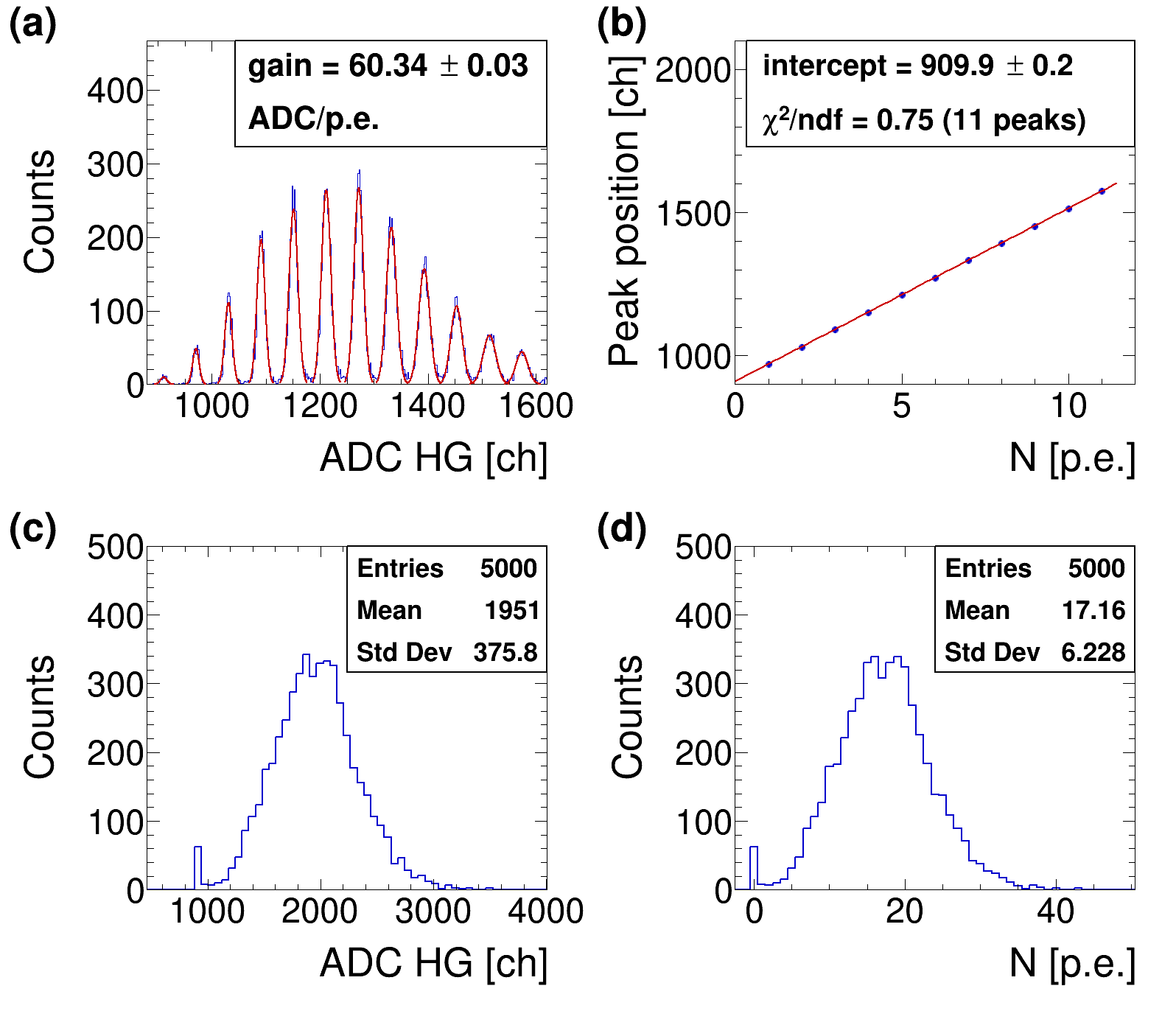}
  \caption{Representative single-photoelectron calibration at 56~V. 
  (a) LED spectrum with resolved photoelectron peaks. 
  (b) Linear fit to the peak centroids, which determines the zero-photoelectron
  intercept $Q_0$ and the single-photoelectron gain
  $g_{\mathrm{SPE}}$.
  (c) ${}^{90}$Sr ADC spectrum selected 
  by the T1--T2 coincidence. 
  (d) Corresponding photoelectron-equivalent distribution after pedestal
  subtraction and conversion using $g_{\mathrm{SPE}}$.
  }
\label{fig:calibration}
\end{figure}

At low LED intensity, individual photoelectron peaks were resolved in the ADC spectrum. 
Their fitted centroids were described by
\begin{equation}
Q_n=Q_0+n\,g_{\mathrm{SPE}},
\label{eq:spe}
\end{equation}
where $n$ is the photoelectron-peak index, $Q_0$ is the
zero-photoelectron intercept and
$g_{\mathrm{SPE}}$ is the single-photoelectron gain in ADC channels
per photoelectron.
The representative 56-V calibration in Fig.~\ref{fig:calibration} gave
$g_{\mathrm{SPE}}=60.34\pm0.03$ ADC/p.e. and $Q_0=909.9\pm0.2$ ADC channels,
with $\chi^2/\mathrm{ndf}=0.75$ for 11 peaks.
At each bias voltage, we subtracted the pedestal measured in the
${}^{90}$Sr run from the ADC values and divided the result by
$g_{\mathrm{SPE}}$ to obtain the photoelectron-equivalent yield.
Figs.~\ref{fig:calibration}(c) and (d) show the ADC spectrum and the
corresponding photoelectron-equivalent distribution at 56~V.
A linear fit to $g_{\mathrm{SPE}}$ as a function of bias voltage, extrapolated to zero 
gain, yielded a breakdown voltage of $V_{\mathrm{br}}=52.65\pm0.10$~V,
consistent with the value of approximately 53~V reported in the manufacturer's data 
sheet~\cite{s13360}.

\subsection{Discriminator Threshold Calibration and Selection}
\label{sec:dark}

The slow-shaper charge and fast-discriminator signals in the EASIROC 
ASIC are processed through separate shaping paths. Therefore, the 
single-photoelectron gain obtained from the slow-shaper ADC measurement 
in Sec.~\ref{sec:spe} cannot be applied directly to the discriminator 
threshold DAC. To express the discriminator threshold in 
photoelectron-equivalent units, the fast-discriminator response was 
calibrated independently using the dark-count staircase.

\begin{figure}[!t]
\centering
\includegraphics[width=\columnwidth]{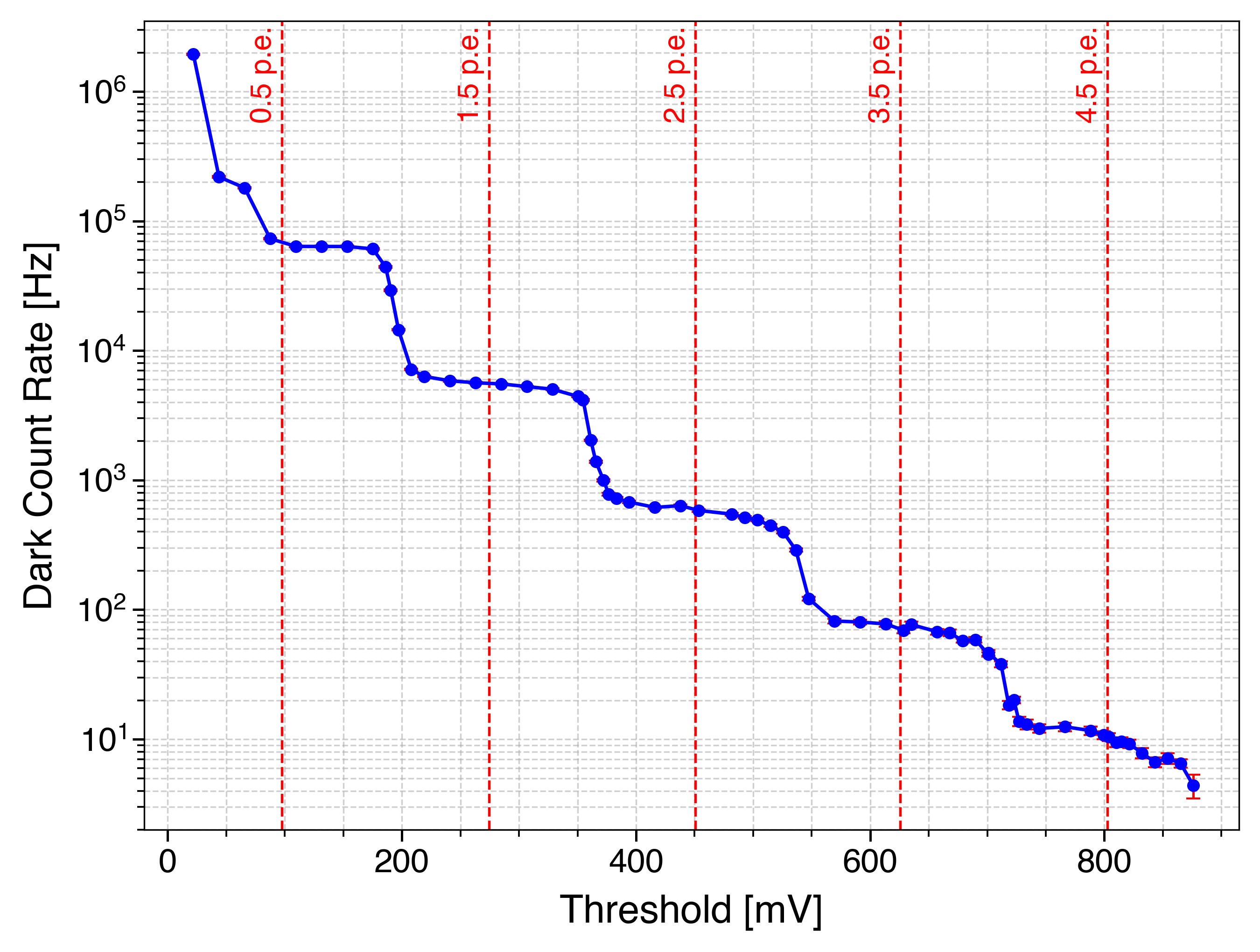}
  \caption{Dark-count rate as a function of the discriminator threshold
  voltage at 56~V. The dashed vertical lines indicate the threshold
  positions corresponding to 0.5, 1.5, 2.5, 3.5, and 4.5~p.e.}
\label{fig:dark}
\end{figure}

With the $^{90}$Sr source removed, the discriminator threshold was scanned 
while the discriminator output rate was recorded with a scaler. 
As shown in Fig.~\ref{fig:dark}, the measured dark-count rate exhibits step-like 
decreases as the threshold passes successive photoelectron-equivalent amplitudes.
The horizontal axis of Fig.~\ref{fig:dark} was converted from the
10-bit discriminator DAC setting using a calibration factor of
approximately $-2.2$~mV per DAC count.
The observed transitions were used to identify the 
DAC settings corresponding to photoelectron-equivalent thresholds of 
0.5, 1.5, 2.5, 3.5, and 4.5~p.e. The resulting DAC settings and measured
dark-count rates at 56~V are summarized in Table~\ref{tab:dark}.
Because the DAC output is subtracted from an external reference voltage, 
a larger DAC setting corresponds to a lower effective threshold.

For the laboratory measurement, the operational threshold was defined 
as the lowest candidate threshold at which the measured single-channel 
dark-count rate did not exceed the adopted maximum:
\begin{equation}
  n_{\mathrm{thr}}
  =
  \min\{n:R_{\mathrm{dark}}(n)\leq R_{\max}\},
  \label{eq:threshold}
\end{equation}
where $n$ is a candidate discriminator threshold in 
photoelectron-equivalent units, $R_{\mathrm{dark}}(n)$ is the measured 
single-channel dark-count rate at that threshold, and $R_{\max}$ is the 
maximum acceptable dark-count rate. In this study, $R_{\max}$ was set 
to 1.11~kHz, corresponding to 1\% of the expected per-segment rate of 
111~kHz. 

\begin{table}[!t]
  \caption{Measured dark-count rates at candidate thresholds at 56~V.}
  \label{tab:dark}
  \centering
  \small
  \begin{tabular}{cccc}
    \hline
    $n_{\mathrm{thr}}$ & DAC setting & $R_{\mathrm{dark}}$ 
    & $R_{\mathrm{dark}}\leq R_{\max}$ \\
    \hline
    0.5~p.e. & 883 & $\sim$67~kHz & No \\
    1.5~p.e. & 803 & 5.57~kHz & No \\
    \textbf{2.5~p.e.} & \textbf{723} & \textbf{0.584~kHz} & \textbf{Yes} \\
    3.5~p.e. & 643 & 0.069~kHz & Yes \\
    4.5~p.e. & 563 & 0.010~kHz & Yes \\
    \hline
  \end{tabular}
\end{table}

As shown in Table~\ref{tab:dark}, the dark-count rate decreased from 
5.57~kHz at 1.5~p.e. threshold to 0.584~kHz at 2.5~p.e. threshold. 
Therefore, 2.5~p.e. was 
the lowest threshold satisfying the adopted limit and was selected as 
the operational threshold at 56~V. 


\subsection{Operating Bias-Voltage Selection}
\label{sec:operating}

After fixing the discriminator threshold at 
$n_{\mathrm{thr}}=2.5$~p.e., the ${}^{90}$Sr response was measured at 
bias voltages of 55, 56, and 57~V. 
The separation between the signal and the fixed 
threshold was quantified by
\begin{equation}
  \mathrm{SP}=\frac{\mu-n_{\mathrm{thr}}}{\sigma},
  \label{eq:sp}
\end{equation}
where $\mu$ and $\sigma$ are the mean and standard deviation of the 
${}^{90}$Sr photoelectron-equivalent distribution, respectively.

\begin{table}[!t]
  \caption{Separation power at a fixed discriminator threshold of 
  2.5~p.e.}
  \label{tab:sp}
  \centering
  \small
  \begin{tabular}{ccccc}
    \hline
    Bias voltage & $\Delta V$ & $\mu$ & $\sigma$ & SP \\
     & (V) & (p.e.) & (p.e.) & \\
     \hline
     55~V & 2.35 & 14.46 & 5.62 & 2.13 \\
     \textbf{56~V} & \textbf{3.35} & \textbf{17.16} & \textbf{6.23} 
     & \textbf{2.35} \\
     57~V & 4.35 & 18.94 & 7.04 & 2.34 \\
     \hline
  \end{tabular}
\end{table}

Table~\ref{tab:sp} summarizes the overvoltage, the measured 
${}^{90}$Sr response parameters, and the resulting separation power at 
each bias voltage. The largest separation power was obtained at 56~V, 
corresponding to an overvoltage of 3.35~V. This value is close to the 
3-V overvoltage used to specify the device characteristics in the 
manufacturer's data sheet~\cite{s13360}. Accordingly, 56~V and 
2.5~p.e. were adopted as the bias voltage and discriminator threshold, 
respectively, for the subsequent measurements of segment performance.

\section{Results and Projected System Performance}

\subsection{Conditional Detection Efficiency}
\label{sec:efficiency}

The detection efficiency of the BVH segment was measured using events 
selected by the T1--T2 coincidence. The conditional efficiency was 
defined as
\begin{equation}
  \epsilon_{\mathrm{BVH}}^{\mathrm{cond}}
  =
  \frac{N_{\mathrm{BVH}\cap T1\cap T2}}
       {N_{T1\cap T2}},
       \label{eq:efficiency}
\end{equation}
where $N_{T1\cap T2}$ is the number of events producing coincident 
signals in T1 and T2, and $N_{\mathrm{BVH}\cap T1\cap T2}$ is the number 
of these events with a valid BVH signal.

\begin{figure}[!t]
  \centering
  \includegraphics[width=\columnwidth]{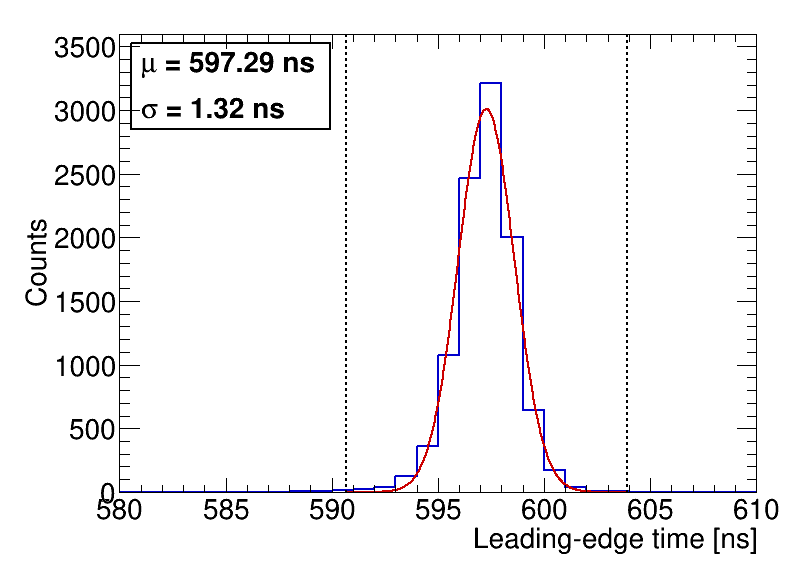}
  \caption{ToT-slewing-corrected leading-edge TDC distribution of the BVH 
  segment for events selected by the T1--T2 coincidence. The histogram 
  shows the measured distribution, the smooth curve a Gaussian fit to the 
  timing peak, and the dotted vertical lines the window used to count 
  valid BVH signals.}
  \label{fig:timing}
\end{figure}

The time walk of the BVH leading-edge discriminator was corrected using 
the measured time over threshold. Figure~\ref{fig:timing} shows the 
resulting leading-edge TDC distribution. A Gaussian function was fitted 
to the timing peak, and events within the window indicated by the dotted 
vertical lines were counted as valid BVH signals.

Among 10,240 events selected by the T1--T2 coincidence, 10,184 events 
contained a valid BVH signal. The resulting conditional efficiency was
\begin{equation}
  \epsilon_{\mathrm{BVH}}^{\mathrm{cond}}
  =
  \frac{10\,184}{10\,240}
  =
  99.453^{+0.073}_{-0.083}\%,
  \label{eq:effresult}
\end{equation}
where the asymmetric statistical uncertainty is the 68\% 
Clopper--Pearson confidence interval for binomial counting statistics. 
The lower bound of the interval, 99.370\%, remains above the 99\% design 
target.

As shown by the Geant4 comparison in Fig.~\ref{fig:edep}, the beta 
rays selected by the T1--T2 coincidence deposit energy in the BVH 
segment on a scale comparable to that of 1-GeV/$c$ pions. The measured 
conditional efficiency therefore supports that the optimized BVH segment 
satisfies the efficiency requirement under energy-deposition conditions 
relevant to the E45 pion beam.

\subsection{Rate Stability of the Segment Response}
\label{sec:rate}

The maximum beam-induced rate expected for a single BVH segment is 
approximately 111~kHz in the actual experiment. To evaluate the stability of 
the segment response near and above this rate, a pulsed LED was used to generate signals at 
repetition rates ranging from 1 to 500~kHz. The LED intensity was adjusted 
to approximately reproduce the mean photoelectron yield measured with the 
${}^{90}$Sr source at the adopted operating conditions of 56~V and 
2.5~p.e.
The resulting mean photoelectron yields 
and distribution widths (standard deviations) are summarized in Table~\ref{tab:rate}.

\begin{table}[!t]
  \caption{Photoelectron yield as a function of LED pulse rate.}
  \label{tab:rate}
  \centering
  \small
  \begin{tabular}{ccc}
    \hline
    LED rate & Mean $N_{\mathrm{p.e.}}$ & $\sigma_{N_{\mathrm{p.e.}}}$ \\
     & (p.e.) & (p.e.) \\
     \hline
     1~kHz   & 16.27 & 6.26 \\
     5~kHz   & 16.46 & 6.38 \\
     10~kHz  & 16.41 & 6.36 \\
     50~kHz  & 16.38 & 6.44 \\
     100~kHz & 16.27 & 6.42 \\
     500~kHz & 16.44 & 6.93 \\
     \hline
  \end{tabular}
\end{table}

At 100~kHz, the tested rate closest to the expected maximum segment rate 
of 111~kHz, the mean response was 16.27~p.e. with a standard deviation 
of 6.42~p.e. Across the full tested range, the mean response varied from 
16.27 to 16.46~p.e., corresponding to a variation of less than 1.2\%, 
with no systematic decrease as the rate increased. Even at 500~kHz, 
approximately 4.5 times the expected maximum segment rate, the mean 
response remained stable at 16.44~p.e., although the distribution width 
increased to 6.93~p.e. The stable response near and above 111~kHz, 
together with the large separation from the 2.5-p.e. discriminator 
threshold, supports stable segment operation at the expected beam rate.

\subsection{3-D Matrix Simulation Study}
\label{sec:projection}

A full-geometry Geant4 simulation was performed to construct the 3-D 
matrix beam region and evaluate the projected performance of the beam-veto 
system. 
The incident $\pi^-$ beam momentum was set to 1.0~GeV/$c$, and its
horizontal position profile was modeled by a Gaussian distribution
with $\sigma_x=22.9$~mm.
The simulation included BVH1, BH2, and BVH2 in their experimental 
geometry. BVH1, BH2, and BVH2 were modeled with 22, 15, and 32
vertically oriented scintillator segments, respectively.

The beam region was first constructed using simulated non-interacting 
beam events. For each BH2 segment, the coincident BVH1--BVH2 hit pairs 
were recorded in a two-dimensional map. Each populated cell was expanded 
to a $3\times3$ block, including its adjacent and diagonal cells, to 
account for a possible beam profile broader than that in the nominal 
simulation. The union of these blocks defined the beam region for the 
corresponding BH2 segment. The collection of the BVH1--BVH2 maps for all 
BH2 segments constitutes the 3-D matrix.

\begin{figure}[!t]
  \centering
  \includegraphics[width=0.90\columnwidth]{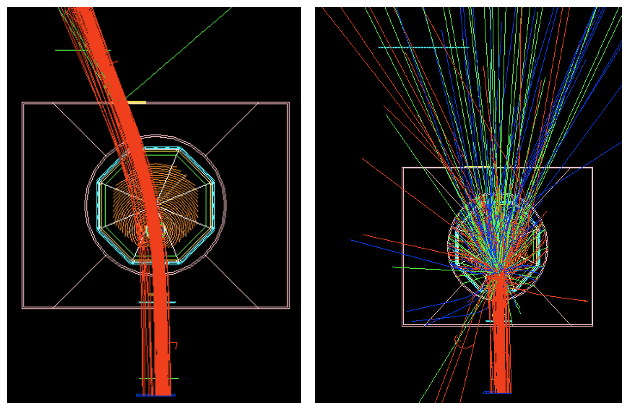}
  \caption{Representative Geant4 event displays for a non-interacting 
  beam event (left) and a $\pi^-p\rightarrow\pi\pi N$ reaction event 
  (right).}
  \label{fig:eventdisplay}
\end{figure}

\begin{figure}[!t]
  \centering
  \includegraphics[width=\columnwidth]{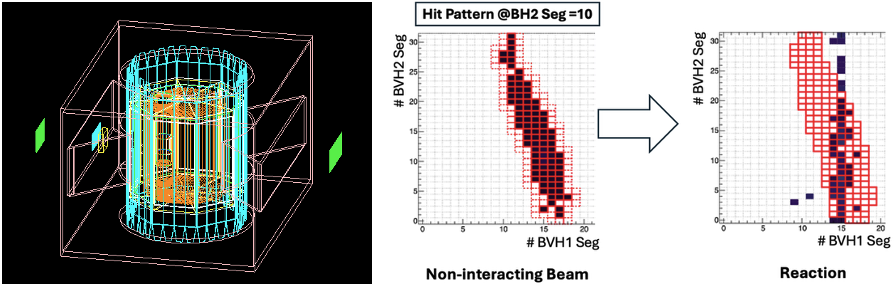}
  \caption{Full detector geometry used in the 3-D matrix simulation 
  (left) and representative BVH1--BVH2 hit-pattern maps for a fixed BH2 
  segment (right). The beam-through hit pattern defines the beam region 
  used to evaluate $\epsilon_{\mathrm{matrix}}$ and $P_{\mathrm{over}}$.}
  \label{fig:matrix}
\end{figure}

A simulated $\pi^- p\rightarrow\pi\pi N$ sample was then propagated 
through the same detector geometry. Representative non-interacting beam 
and reaction events are shown in Fig.~\ref{fig:eventdisplay}, and the 
corresponding BVH1--BVH2 hit-pattern maps are shown in 
Fig.~\ref{fig:matrix}. 

The matrix efficiency for non-interacting beam events and the reaction 
over-veto probability were defined as
\begin{align}
  \epsilon_{\mathrm{matrix}}
  &=
  \frac{N_{\mathrm{beam}}^{\mathrm{in}}}
       {N_{\mathrm{beam}}},
       \label{eq:matrixeff}\\
       P_{\mathrm{over}}
       &=
       \frac{N_{\mathrm{rxn}}^{\mathrm{in}}}
            {N_{\mathrm{rxn}}},
	    \label{eq:pover}
\end{align}
where $N_{\mathrm{beam}}$ and $N_{\mathrm{rxn}}$ are the total
numbers of simulated non-interacting beam and reaction events,
respectively, and $N_{\mathrm{beam}}^{\mathrm{in}}$ and
$N_{\mathrm{rxn}}^{\mathrm{in}}$ are the corresponding numbers
of events whose segment combinations fall inside the beam region.
Here, $\epsilon_{\mathrm{matrix}}$ represents 
the efficiency with which the 3-D matrix identifies non-interacting beam 
events, whereas $P_{\mathrm{over}}$ represents the probability that a 
genuine reaction event is incorrectly classified as a beam event.

The simulation gave 
$\epsilon_{\mathrm{matrix}}=98.80\pm0.01\%$ and 
$P_{\mathrm{over}}=1.10\pm 0.01\%$
for the simulated $\pi^-p\rightarrow\pi\pi N$ reactions, where the 
uncertainties are statistical only and correspond to one standard 
deviation.

Using the measured conditional efficiency of a single BVH segment, 
$\epsilon_{\mathrm{BVH}}^{\mathrm{cond}}=99.453^{+0.073}_{-0.083}\%$, 
the projected veto efficiency for BVH1 and 
BVH2, conditional on a valid BH2 hit, was calculated as
\begin{equation}
  \epsilon_{\mathrm{veto}|\mathrm{BH2}}^{\mathrm{proj}}
  =
  \epsilon_{\mathrm{matrix}}
  \left(\epsilon_{\mathrm{BVH}}^{\mathrm{cond}}\right)^2
  =
  97.72\pm0.16\%,
  \label{eq:projection}
\end{equation}
assuming identical segment efficiencies for BVH1 and BVH2 and 
independent responses of the two hodoscopes; the uncertainty is 
statistical, propagated from Eq.~\eqref{eq:effresult}.

For a rate $R_{\mathrm{beam}}$ of beam-induced false triggers before 
the veto, the projected residual rate is
\begin{equation}
  R_{\mathrm{res}}^{\mathrm{proj}}
  =
  \left(
  1-\epsilon_{\mathrm{veto}|\mathrm{BH2}}^{\mathrm{proj}}
  \right)R_{\mathrm{beam}}.
  \label{eq:rateprojection}
\end{equation}
The beam background of 7~k/spill estimated in Sec.~I corresponds
to $R_{\mathrm{beam}} \approx 3.5~\mathrm{kHz}$ during extraction.
The projected residual background is approximately 160 triggers
per spill (80~Hz), well below the DAQ target of 3~k/spill.

\section{Conclusion}
\label{sec:conclusion}

A thin plastic-scintillator counter with an embedded wavelength-shifting 
fiber and SiPM readout was developed for the 3-D matrix beam-veto system 
for the J-PARC E45 experiment.
Beta rays from a ${}^{90}$Sr source were selected by the T1--T2 
coincidence, and a Geant4 simulation confirmed that their energy 
deposition in the 2-mm-thick BVH segment is comparable to that of 
1-GeV/$c$ pions. Single-photoelectron and dark-count measurements were 
used to determine the operating conditions of a 56-V SiPM bias voltage 
and a 2.5-p.e. discriminator threshold.

At the adopted operating conditions, the conditional segment efficiency 
was measured to be 
$99.453^{+0.073}_{-0.083}\%$, with the lower bound of the 68\% 
Clopper--Pearson confidence interval remaining above the 99\% design 
target. Under LED pulsed loading, the mean response varied by less than 
1.2\% up to 500~kHz, approximately 4.5 times the expected maximum 
per-segment beam rate of 111~kHz. These results demonstrate that the 
optimized BVH segment satisfies the required detection efficiency and 
maintains stable response at the expected operating rate.

The 3-D matrix simulation yielded a matrix efficiency of 
$98.80\pm0.01\%$ and a reaction over-veto probability of approximately 
1.1\%. Combining the matrix efficiency with the measured conditional 
segment efficiency, and assuming identical and independent responses 
for BVH1 and BVH2, gave a projected veto efficiency of 
$97.72\pm0.16\%$, conditional on a valid BH2 hit. 
For the estimated 
beam-induced false-trigger rate of approximately 7~k/spill, 
the corresponding residual rate was approximately 160 triggers per spill (80~Hz during extraction), 
much smaller than the DAQ target of 3~k/spill. 
The segment measurements and full-geometry simulation therefore support 
the implementation of the 3-D matrix beam-veto system for the E45 
experiment.

\section*{Acknowledgment}

This work was supported by the National Research Foundation of Korea (NRF) grant funded by the Korean government (MSIT) under Grant No. RS-2024-00355188.


\end{document}